\documentclass[journal]{IEEEtran}

\usepackage{fancyhdr}
\usepackage{url}

\usepackage{xcolor,soul,framed} %,caption

\colorlet{shadecolor}{yellow}
\usepackage[pdftex]{graphicx}
\graphicspath{{../pdf/}{../jpeg/}}
\DeclareGraphicsExtensions{.pdf,.jpeg,.png}

\usepackage[cmex10]{amsmath}
\usepackage{array}
\usepackage{mdwmath}
\usepackage{mdwtab}
\usepackage{eqparbox}
\usepackage{url}
\usepackage{algorithm}
\usepackage{comment}
\usepackage{algpseudocode}
\usepackage{booktabs}
\usepackage{makecell}
\usepackage{multirow}
\usepackage{graphicx}

\usepackage{subcaption}
\usepackage{caption}

\usepackage{subfig} % pro subfloat
\usepackage{subcaption} % místo subfig

\algrenewcommand\alglinenumber[1]{}  % skryje 0:,1:,2:...

\usepackage{soul} % needed by cfm for strikethrough text \st{}

\usepackage{acronym}

\acrodef{CIR}{channel impulse response}
\acrodef{DS}{delay spread}
\acrodef{MMW}[mmWave]{millimeter-wave}
\acrodef{CMW}[cmWave]{centimeter wave}
\acrodef{FMCW}[FMCW]{frequency modulated continuous wave}
\acrodef{FSPL}[FSPL]{free space path loss}
\acrodef{FFT}[FFT]{fast fourier transform}
\acrodef{IFFT}[IFFT]{inverse fast fourier transform}
\acrodef{USB}[USB]{upper sideband}
\acrodef{LSB}[LSB]{lower sideband}
\acrodef{IRR}{image rejection ratio}
\acrodef{SNR}{signal to noise ratio}
\acrodef{MPC}{multipath component}
\acrodef{LOS}{line-of-sight}
\acrodef{NLOS}{non-line-of-sight}
\acrodef{GPS}{global positioning system}
\acrodef{TX}{transmitter}
\acrodef{RX}{receiver}
\acrodef{ATT}{attenuator}
\acrodef{G}{gain}
\acrodef{RP}{relative power}
\acrodef{PDP}{power delay profile}
\acrodef{OWGA}{open waveguide antenna}
\acrodef{HPBW}{half power beam width}
\acrodef{NR}{New Radio}
\acrodef{5G}{fifth-generation}
\acrodef{AI}{artificial intelligence}
\acrodef{ML}{machine learning}
\acrodef{ITS}{intelligent transportation system}

\acrodef{ADC}{analog-to-digital converter}
\acrodef{FEEC}{Faculty of Electrical Engineering and Communication}
\acrodef{BUT}{Brno University of Technology}
\acrodef{RMS}{root mean square}
\acrodef{DS}{delay spread}
\acrodef{DACs}{digital-to-analog converters}
\acrodef{FMCW}[FMCW]{frequency modulated continuous wave}
\acrodef{FSPL}[FSPL]{free space path loss}
\acrodef{PL}[PL]{path loss}
\acrodef{FFT}[FFT]{fast fourier transform}
\acrodef{IFFT}[IFFT]{inverse fast fourier transform}
\acrodef{USB}[USB]{upper sideband}
\acrodef{LSB}[LSB]{lower sideband}
\acrodef{IRR}{image rejection ratio}
\acrodef{SNR}{signal to noise ratio}
\acrodef{GPS}{global positioning system}
\acrodef{RF}{radio frequency}
\acrodef{ATT}{attenuator}
\acrodef{G}{gain}
\acrodef{RP}{relative power}
\acrodef{PDP}{power delay profile}
\acrodef{OWGA}{open waveguide antenna}
\acrodef{HPBW}{half power beam width}
\acrodef{AGV}{autonomous ground vehicles}
\acrodef{CTF}{channel transfer function}
\acrodef{V2V}{-to-vehicle}
\acrodef{V2I}{vehicle-to-infrastructure}
\acrodef{V2X}{vehicle-to-everything}
\acrodef{SNR}{signal-to-noise ratio}
\acrodef{SSD}{solid-state drive}
\acrodef{I}{in-phase}
\acrodef{Q}{quadrature}
\acrodef{PDF}{probability density function}
\acrodef{CDF}{cumulative distribution function}
\acrodef{ITSs}{intelligent transportation systems}
\acrodef{ISAC}{integrated sensing and communication}
\acrodef{S-MPCs}{sensing multi-path components}
\acrodef{C-MPCs}{clutter multi-path components}
\acrodef{MCD}{\ac{MPC} distance}
\acrodef{ETSI}{European Telecommunications Standards Institute}
\acrodef{FCC}{Federal Communications Commission}
\acrodef{URLLC}{ultra-reliable low-latency communications}
\acrodef{3GPP}{3rd Generation Partnership Project}
\acrodef{UTD}{Uniform Theory of Diffraction}
\acrodef{LSF}{local scattering function}
\acrodef{DFT}{discrete Fourier transformation}
\acrodef{UMi}{urban microcell}

\fancypagestyle{IEEEtitlepagestyle}
{
    \fancyhf{}
    \fancyhead[C]{IEEE Antennas and Wireless Propagation Letters, vol. 25, no. 9, pp. 3821-3825, Sept. 2026, \url{https://doi.org/10.1109/LAWP.2026.3720404}}
}

\begin{document}
\bstctlcite{IEEEexample:BSTcontrol}
    \title{Measurement and Characterization of Dual-Band Vehicle-to-Vehicle Millimeter-Wave Propagation Channels at 60 and 80\,GHz}
  \author{Radek~Zavorka,
      Tomas~Mikulasek,
      Josef~Vychodil,
      Aniruddha~Chandra,
      Hussein~Hammoud,
      Jaroslaw Wojtun,
      Jan~M.~Kelner,
      Cezary~Ziolkowski,
      Christoph~Mecklenbrauker,
      Alexandr~Otahal,
      Jiri~Blumenstein,
      Ales~Prokes

  \thanks{Received 20 April 2026; revised 25 April 2026; accepted 28 April 2026.
Date of publication 30 April 2026; date of current version 8 May 2026.}
\thanks{This work was supported in part by the Czech Science Foundation under Grant 23-04304L, “Multi-band prediction of millimeter-wave propagation effects for
dynamic and fixed scenarios in rugged time varying environments,” and in part
by the National Science Centre, Poland, through the OPUS-22 (LAP) Call in
the Weave Program under Grant 2021/43/I/ST7/03294. The work of A. Chandra is supported by the Chips-to-Startup (C2S) program no. EE-9/2/2021-R\&D-E from MeitY, GoI. \textit{(Corresponding author: Radek Zavorka.)}}
\thanks{Radek Zavorka, Tomas Mikulasek, Josef Vychodil, Alexandr Otahal, Jiri Blumenstein, and
Ales Prokes are with the Brno University of Technology, 616 00 Brno, Czech
Republic (e-mail: xzavor03@vut.cz).}
\thanks{Jaroslaw Wojtun, Jan M. Kelner, and Cezary Ziolkowski are with the Institute of Communications Systems, Military University of Technology, Warsaw,
Poland.}
\thanks{Aniruddha Chandra is with the ECE Department, National Institute of Technology, Durgapur, India.}
\thanks{Hussein Hammoud is with the University of Southern California Los Angeles, CA, USA}
\thanks{Christoph Mecklenbrauker is with the Institute of Telecommunications, TU Wien, Vienna, Austria.}
\thanks{Digital Object Identifier XX.XXXX/LAWP.2026.XXXXXXX
}

  }%

% ====================================================================
\maketitle

% === ABSTRACT ====================================================================
% =================================================================================
\begin{abstract}
%\boldmath
Vehicle-to-vehicle (V2V) communication at millimeter-wave (mmWave) frequencies is a key enabler of high-data-rate and low-latency applications, but it is strongly affected by rapid channel dynamics. This paper presents a measurement-based characterization and modeling of dual-band V2V channels at 60\,GHz and 80\,GHz in selected scenarios within an urban campus environment. A dual-band channel sounding campaign was conducted using synchronized transmitters and receivers mounted on moving vehicles to capture time-varying channel impulse responses (CIRs) under different mobility conditions. From the measured data, the root mean square (RMS) delay spread, RMS Doppler spread, and estimated $K$-factor were extracted and statistically analyzed. In addition, the correlation distance of the RMS delay and Doppler spreads are evaluated for the selected scenarios, and a deterministic two-point characterization of the mean estimated $K$-factor is presented. The results indicate that the RMS delay spread remains below 30\,ns for most scenarios, while the highest RMS Doppler spread reaches 2.5\,kHz at 80\,GHz in the approaching scenario. Moreover, a broader $K$-factor distribution is observed at 80\,GHz, indicating scenario and frequency dependence.
\end{abstract}

% === KEYWORDS ====================================================================
% =================================================================================

% \fi
\IEEEpeerreviewmaketitle

% ====================================================================
% ====================================================================
% ====================================================================

% === I. INTRODUCTION =============================================================
% =================================================================================
\section{Introduction}

\label{sec:introduction}
\IEEEPARstart{V}{ehicle}\ac{V2V} communication is a key enabler for direct information exchange, coordinated maneuvers, and autonomous driving in future \acp
{ITS} \cite{ITS_1, ITS_2}. While current \ac{V2X} technologies predominantly operate below 6\,GHz \cite{V2V_sub6ghz}, the rapidly increasing demand for higher data rates, low-latency links, and high-resolution sensing has motivated the migration toward \ac{MMW} frequency bands \cite{V2V_mmw}. Among these, the 60\,GHz V-band and the 80\,GHz E-band have emerged as highly attractive candidates due to their wide available bandwidth, compact antenna dimensions, and fine spatial resolution.
The evolution of \ac{V2X} communication has been progressively driven by \ac{3GPP} Releases 16, 17, and 18, each introducing key enhancements that support safer, more efficient, and more capable automated mobility \cite{rel16_1, rel16_2, rel17_1, rel17_2, rel18}.

\subsection{Literature review}

Both sub-6\,GHz and \ac{MMW} bands have been extensively investigated for vehicular communications \cite{Faruk1, China1}. While sub-6\,GHz systems offer robust coverage and reliability, \ac{MMW} frequencies provide large bandwidth and extremely low latency but suffer from increased \ac{PL}, susceptibility to blockage, and stronger dependence on antenna placement \cite{access_models}. These challenges have motivated a broad range of measurement-based studies addressing \ac{MMW} \ac{V2V} propagation in realistic driving conditions.

In addition to large-scale propagation effects, the delay–Doppler characteristics and temporal variability of the \ac{MMW} \ac{V2V} channel have been investigated. Wideband measurements across 56–64\,GHz reported low \ac{RMS} delay spreads under \ac{LOS} conditions, while significantly larger values were observed in obstructed scenarios \cite{V2V_overtaking}. Measurements in open and underground parking facilities showed increased Doppler spreads due to reflections from nearby vehicles and structures \cite{parking_lot}.

Beyond delay–Doppler characteristics, the statistical fading behavior of \ac{MMW} \ac{V2X} channels has also been investigated. The relationship between the $K$-factor and the \ac{RMS} delay spread has been analyzed for both \ac{CMW} and \ac{MMW} frequency bands in \cite{Faruk2}. Recent studies have explored multimodal \ac{ISAC} for high-mobility \ac{V2I} communication, jointly optimizing sensor scheduling and beamforming to improve beam tracking and energy efficiency \cite{Fan2026HMoE, Fan2026LDHMoE}.

Existing studies indicate that \ac{MMW} \ac{V2V} propagation strongly depends on the propagation scenario. However, limited frequency coverage, insufficient analysis of dynamic scenarios, and the lack of direct dual-band \ac{MMW} comparisons under identical conditions motivate further multi-band measurement-based studies.
\vspace{-5mm}
\subsection{Contribution of this paper}

The main contributions of this paper are as follows:
\begin{itemize}
\item Analysis of a dual-band \ac{V2X} measurement campaign at 60\,GHz and 80\,GHz under identical driving conditions.

\item Statistical characterization of \ac{RMS} delay spread, \ac{RMS} Doppler spread, and the $K$-factor for approaching, convoy, T-intersection, and \ac{V2I} scenarios.

\item Correlation-distance analysis for the selected scenarios using \ac{RMS} delay and Doppler spreads.

\item Comparative analysis of the mean estimated $K$-factor at 60 and 80\,GHz, including a deterministic two-point characterization of the measured values.
\end{itemize}

% === II. Description of measured scenarios ========================
% =================================================================================
\vspace{-2mm}
\section{Description of measurement campaign}
\label{sec:descriptions_scenario}
Throughout the measurement, the \acp{CIR} were captured simultaneously at both frequency bands. The measurement was carried out on the campus of the \ac{FEEC}, \ac{BUT}, Brno, Czech Republic, specifically in the area between the T12 building on Technicka Street, the sports complex, and the adjacent parking lot. This location was selected because it offers a combination of open-space conditions and nearby reflecting structures, making it suitable for \ac{V2X} measurements in an urban campus environment. A visualization of the measurement setup and the surrounding environment is provided in Fig. 1, while Table I summarizes the main parameters.

The studied scenarios included approaching (appr.), convoy motion (\ac{LOS} convoy (L-con.) and obstructed convoy \mbox{(O-con.)}), T-intersection crossing (T-int.), and passing-by (\ac{V2I}), each recorded in multiple realizations. The term approaching scenario denotes the complete vehicle encounter, including the approaching phase, the passing point, and the subsequent moving-away phase. In the \mbox{T-intersection} crossing scenario, one vehicle entered the main road from a side street while the other vehicle traveled straight through the intersection. The passing-by scenario represents a mobile-to-stationary configuration, where one vehicle was parked at the roadside and the other vehicle passed by.

% === III. Measurement setup =======================================
% =================================================================================
\section{Dual-Band Measurement setup}
\label{sec_setup}
The Xilinx Zynq UltraScale+ RFSoC ZCU111 board is employed as the transmit baseband subsystem. Its high-speed \ac{DACs}, clocked at 6.144\,GSPS, generate the intermediate-frequency excitation signal in complex I/Q form. A \ac{FMCW} waveform is used as the probing signal to obtain a maximally flat received spectrum.

The sounding bandwidth is $B = 2.048\,\mathrm{GHz}$ with a sweep duration of $T = 8\,\mu\mathrm{s}$, enabling a fast measurement rate of $f_{\mathrm{meas}} = 1/T = 125\,\mathrm{kHz}$ (i.e., 125{,}000 measurements per second). Since proper characterization of realistic \ac{V2V} scenarios requires measurement intervals on the order of seconds, the resulting data volume becomes extremely large. Although the acquisition window is 128\,$\mu$s long, corresponding to 16 \ac{FMCW} sweeps, only a single sweep with a duration of 8\,$\mu$s is retained for further processing. Additional details on the high-resolution data-recording principle and dual-band measurement setup are provided in \cite{Zavorka2025CAMA}.

\begin{table}[t]
\centering
\caption{Summary of measurement campaign parameters.}
\label{tab:campaign_parameters}
\begin{tabular}{l l}
\toprule
\textbf{Parameter} & \textbf{Value} \\
\midrule
Carrier frequencies & 60\,GHz, 80\,GHz  \\
Bandwidth & 2.048\,GHz \\
TX/RX antenna type, gain, HPBW & omnidirectional (azimuth), \\
    & 2\,dBi, 30.0$^\circ$ elevation \\
Antennas separation & 20\,cm \\
Waveform type & FMCW \\
Sweep duration &  8\,$\mu s$ \\
CIR snapshots per second &  7810 \\
Samples per CIR &  16384 \\
Vehicle speed range & 35--70\,km/h \\
Scenario length & 4\,s \\
Environment & Urban \\
Scenarios & approaching, convoy,  \\
 & T-intersection crossing, \ac{V2I} \\
 TX vehicle model & Skoda Enyaq \\
 RX vehicle model & Skoda Superb III\\
\bottomrule
\end{tabular}
\vspace{-7mm}
\end{table}

\begin{figure}[htbp]
    \centering
    \includegraphics[width=0.48\textwidth]{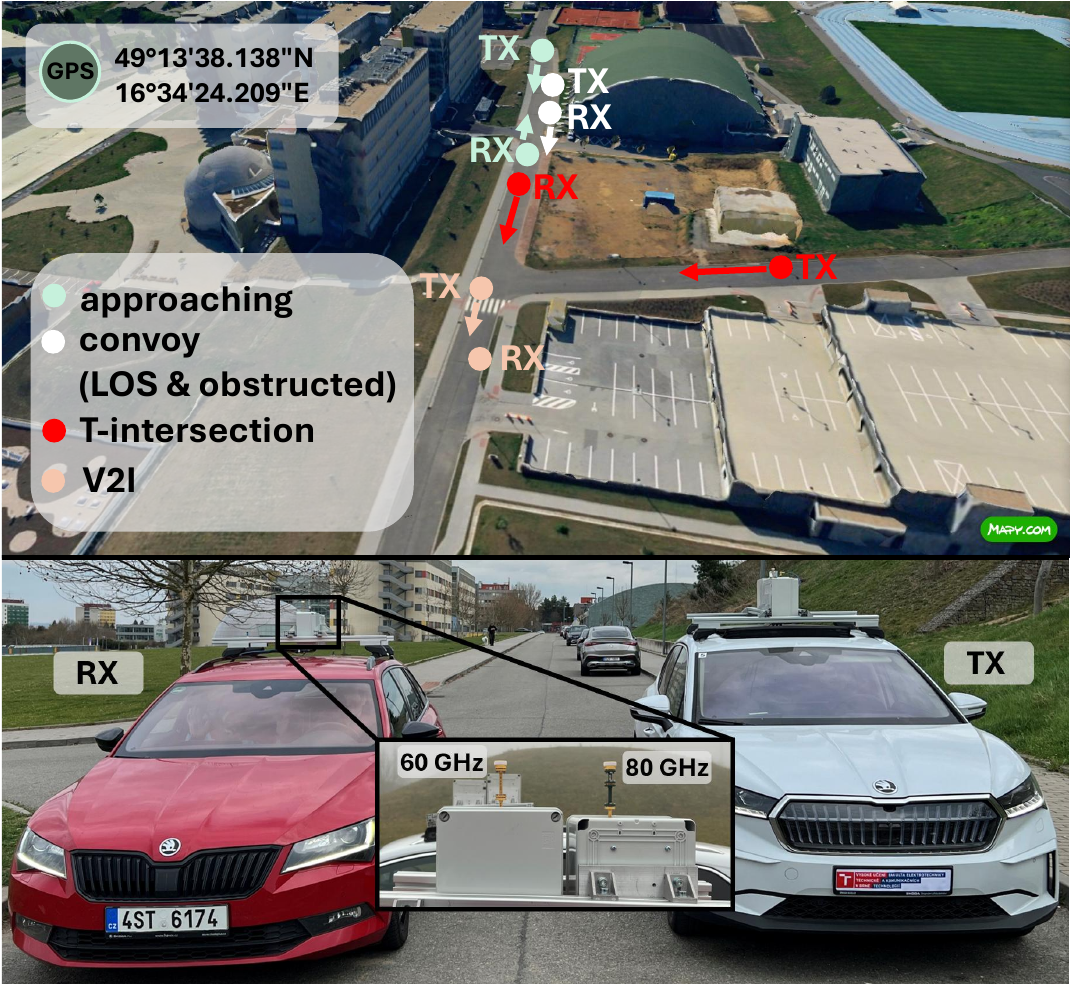}
    \caption{Measurement campaign location with 3D environment view, scenario visualization, and photographs of the vehicles with roof-mounted front-ends and omnidirectional antennas.}
    \label{fig:maps}

\end{figure}

The resulting intermediate-frequency I/Q signal was digitized by 4.096\,GSPS \acp{ADC} on a second Xilinx board, and the data were written to a \ac{SSD} for offline processing.

The same antenna type, SAO-6039030230-12-S1 manufactured by Eravant, was employed at the \ac{TX} and \ac{RX} in both frequency bands to ensure closely matched radiation characteristics, thereby minimizing antenna-induced differences between the two measurement bands. %The antennas exhibit a half-power beamwidth of 30.0$^\circ$.
The system calibration and data preprocessing techniques used to obtain the \acp{CIR} are described in detail in \cite{radek_access}.

% === V. Characterization of propagation properties ========================================
% =================================================================================
\vspace{-2mm}
\section{Characterization of Propagation Properties}
\label{sec_char_CIR}

Key time and frequency domain channel parameters, including the \ac{RMS} delay spread, \ac{RMS} Doppler spread, and estimated $K$-factor, are extracted and analyzed to characterize short-range, high-mobility \ac{MMW} vehicular links at both 60 and 80\,GHz. The parameter values reported in existing \ac{V2V} studies and their comparison with the results obtained in this work are summarized in Table \ref{tab:v2v_literature_overview}. The observed differences are primarily attributed to variations in the carrier frequency, the \ac{CIR} snapshot period of the channel sounder, measured bandwidth and the relative velocity between the \ac{TX} and \ac{RX}.

\begin{table}[ht]
\centering
\caption{Reported \ac{RMS} delay spread, \ac{RMS} Doppler spread, and $K$-factor in \ac{V2X} literature.}
\label{tab:v2v_literature_overview}
\footnotesize
\setlength{\tabcolsep}{2.5pt}
\renewcommand{\arraystretch}{1.05}
\begin{tabular*}{\columnwidth}{@{\extracolsep{\fill}} l c c c c @{}}
\toprule
\textbf{Ref.} &
\makecell{\textbf{$f_c$}\\\textbf{[GHz]}} &
\makecell{\textbf{RMS delay}\\\textbf{[ns]}} &
\makecell{\textbf{RMS Doppler}\\\textbf{[Hz]}} &
\makecell{\textbf{$K$-factor}\\\textbf{[dB]}} \\
\midrule
\textbf{This work} &
\textbf{60} &
\textbf{2.06--23.20} &
\textbf{583--2069} &
\textbf{-8--6} \\
 &
\textbf{80} &
\textbf{1.70--49.79} &
\textbf{173--2557} &
\textbf{-8.5--11} \\
\cite{Laura} &
5.9 &
43--275 &
29--306 &
-- \\
\cite{china} &
5.9 &
50--220 &
130--450 &
-5--8 \\
\cite{Kfactor_Zhu} &
0.43 &
-- &
-- &
-10--10 \\
\cite{erich} &
60 &
1--4 &
120--350 &
11--41 \\
\cite{reroma} &
60 &
5--110 &
-- &
-- \\
\cite{Hoellinger} &
26 &
25--153 &
-- &
-- \\
\cite{boban} &
30, 60, 73 &
19, 16.3, 10.2 &
-- &
-- \\
\cite{VTS} &
sub-6 -- 60 &
5.24--54.95 &
51--417 &
-- \\
\cite{Faruk2} &
3.2, 34.3, 62.35 &
25--150 &
-- &
-2--15 \\
\bottomrule
\end{tabular*}
\end{table}

\begin{figure}[h]
    \centering
    \begin{subfigure}[b]{0.49\linewidth}
        \centering
        \includegraphics[width=\linewidth]{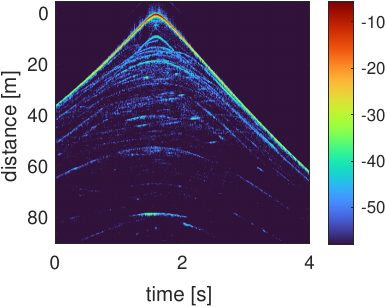}
        \caption{}
        \label{fig:PDP60}
    \end{subfigure}
    \hfill
    \begin{subfigure}[b]{0.49\linewidth}
        \centering
        \includegraphics[width=\linewidth]{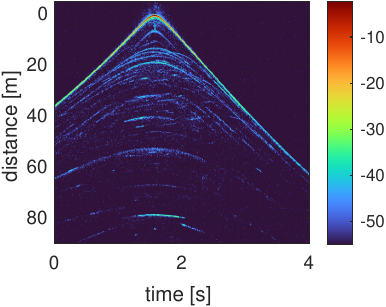}
        \caption{}
        \label{fig:PDP80}
    \end{subfigure}
    \vspace{-6mm}
    \caption{\ac{PDP} for the approaching scenario at 60\,GHz (a) and 80\,GHz (b). The color bar indicates the relative power in dB.} \vspace{-7mm}
    \label{fig:PDPs}
\end{figure}

The time-varying \ac{CIR} is estimated using a time-domain channel sounder and modeled as \(h(t,\tau)=\sum\nolimits_{n=1}^{N(t)} \alpha_n(t)\,\delta\!\left(\tau-\tau_n(t)\right)\), where $h(t,\tau)$ denotes the equivalent complex baseband \ac{CIR}, $N(t)$ is the time-dependent number of resolvable propagation paths, $\alpha_n(t)$ represents the complex-valued gain of the \mbox{$n$-th} path, $\tau_n(t)$ is the corresponding propagation delay, and $\delta(\cdot)$ denotes the Dirac delta function. The distribution of signal power over the excess delay is characterized by the \ac{PDP}, defined as $P(t, \tau)=\lvert h(t,\tau)\rvert^2$. An illustration of the \ac{PDP} for the approaching scenario is shown in Fig.~\ref{fig:PDPs}, where the y-axis is rescaled from \mbox{delay $\tau$} to \mbox{distance $d$} according to $d=c_0 . \tau$, with $c_0$ denoting the speed of light. A threshold of 5\,dB above the noise level is applied, and all values below this threshold are set to zero. This threshold represents a compromise between preserving weak \acp{MPC} and preventing noise-induced overestimation in the estimated channel parameters.
\vspace{-3mm}
\subsection{\ac{RMS} Delay and Doppler Spreads}
\begin{figure}[h]
    \centering
    \begin{subfigure}[b]{0.49\linewidth}
        \centering
        \includegraphics[width=\linewidth]{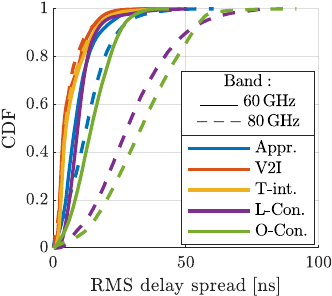}
        \caption{}
        \label{fig:CDF_RMS_Delay}
    \end{subfigure}
    \hfill
    \begin{subfigure}[b]{0.49\linewidth}
        \centering
        \includegraphics[width=\linewidth]{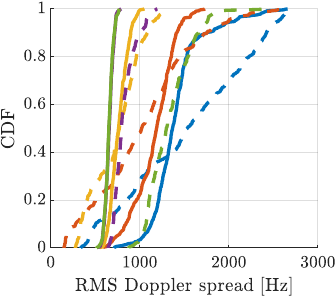}
        \caption{}
        \label{fig:CDF_RMS_Doppler}
    \end{subfigure}
    \caption{Empirical \acp{CDF} for the considered scenarios: \ac{RMS} delay spread (a) and \ac{RMS} Doppler spread (b).}
    \label{fig:CDF_RMS}
    \vspace{-9mm}
\end{figure}

The \ac{RMS} delay spread quantifies temporal channel dispersion due to multipath propagation, whereas the \ac{RMS} Doppler spread describes frequency dispersion caused by relative motion between the \ac{TX}, \ac{RX}, and surrounding scatterers. Both parameters can be expressed as the square root of the second central moment of the corresponding power distribution \(\sigma_{\xi}(\psi)=\sqrt{\overline{\xi^2}(\psi)-\left(\overline{\xi}(\psi)\right)^2}\), where \(\overline{\xi}(\psi)=\frac{\sum_i W(\psi, \xi_i)\xi_i(\psi)}{\sum_i W(\psi, \xi_i)}, \qquad \overline{\xi^2}(\psi)=\frac{\sum_i W(\psi, \xi_i)\xi_i^2(\psi)}{\sum_i W(\psi, \xi_i)}\).
Here, $\psi=t$, $\xi=\tau$, and $W(\xi,\psi)=P(t,\tau)$ for the \ac{RMS} delay spread derived from the \ac{PDP}. For the \ac{RMS} Doppler spread, $\psi=\tau$, $\xi=\nu$, and $W(\xi,\psi)=S(\tau,\nu)$, where $S(\tau,\nu)=\lvert \mathrm{FFT}_t\{h(t,\tau)\}\rvert^2$ denotes the delay--Doppler spectrum and $\nu$ denotes the Doppler frequency. The \ac{RMS} Doppler spread is calculated following Method~2 in \cite{FNWF_Ales}. The \acp{CDF} of the \ac{RMS} delay and Doppler spreads for all scenarios and both frequency bands are shown in Fig.~\ref{fig:CDF_RMS}.
\vspace{-2mm}

\subsection{Correlation distance}
\begin{figure}[h]
    \centering
    \begin{subfigure}[b]{0.49\linewidth}
        \centering
        \includegraphics[width=\linewidth]{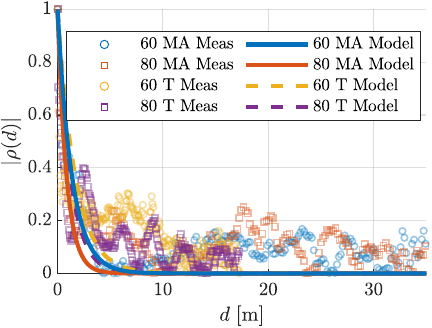}
        \caption{}
        \label{fig:cor_dist_delay}
    \end{subfigure}
    \hfill
    \begin{subfigure}[b]{0.49\linewidth}
        \centering
        \includegraphics[width=\linewidth]{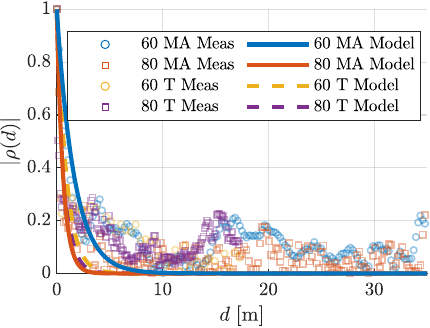}
        \caption{}
        \label{fig:cor_dist_doppler}
    \end{subfigure}
    \caption{Correlation distance for the moving away (MA) and T-int. (T) scenarios: \ac{RMS} delay (a) and Doppler spreads (b).}
    \label{fig:cor_dist}
    \vspace{-3mm}
\end{figure}

The correlation distance was used to evaluate the spatial consistency of the measured channel parameters~\cite{3GPP_TR38901}. Following the spatial autocorrelation approach in~\cite{Ju2021SpatialConsistency, K_factor_model}, the \ac{RMS} delay spread and Doppler spread were modeled as \mbox{$\rho(d)=\exp(-d/\Delta)$}, where $d$ is the \ac{TX}--\ac{RX} separation and $\Delta$ is the correlation distance. The moving-away and T-int. scenarios represent a monotonic increase in \ac{TX}--\ac{RX} separation and a distinct intersection geometry, respectively. The corresponding correlation distances are shown in Fig.~\ref{fig:cor_dist} and summarized in Table~\ref{tab:cor_dist}. In general, the correlation distances are shorter at 80\,GHz than at 60\,GHz, indicating more rapid spatial variations at the higher frequency band. The T-intersection scenario exhibits larger correlation distances for the \ac{RMS} delay spread, whereas the \ac{RMS} Doppler spread is most correlated in the moving-away scenario at 60\,GHz. The obtained values indicate shorter spatial consistency than the \ac{3GPP} \ac{UMi} reference for delay spread. However, the comparison is only qualitative because \ac{3GPP} TR~38.901 does not define \ac{V2V} specific correlation distances, and the present results are based on dynamic \ac{V2V} measurements.

\begin{table}[ht]
\centering
\caption{Correlation distances for selected scenarios.}
\label{tab:cor_dist}
\renewcommand{\arraystretch}{1.15}
\begin{tabular*}{\columnwidth}
{@{\extracolsep{\fill}}lcccc}
\toprule
\multirow{2}{*}{\textbf{Parameter [m]}}
& \multicolumn{2}{c}{\textbf{Moving away}}
& \multicolumn{2}{c}{\textbf{T-intersection}} \\
\cmidrule(lr){2-3}
\cmidrule(l){4-5}
& \textbf{60 GHz}
& \textbf{80 GHz}
& \textbf{60 GHz}
& \textbf{80 GHz} \\
\midrule
\ac{RMS} delay spread
& 1.367 & 0.858 & 1.679 & 1.229 \\
\ac{RMS} Doppler spread
& 1.647 & 0.601 & 0.912 & 0.721 \\
\bottomrule
\end{tabular*}
\vspace{-5mm}
\end{table}

\vspace{-4mm}
\subsection{Estimated K-factor}
The Ricean $K$-factor characterizes the relative strength of the dominant deterministic component with respect to the aggregate power of the scattered \acp{MPC}. In this work, the estimation is performed using the \ac{CTF}, obtained from the measured \ac{CIR} via \ac{DFT}. Although the measured channel is inherently wideband, the estimation can be applied because each frequency component of the CTF can be treated as a narrowband channel realization \cite{widebandK}.

The $K$-factor is evaluated over quasi-stationary intervals of \mbox{$T_{\mathrm{stat}}=100$ ms}. This conservative interval is five times shorter than the approximately 500 ms stationarity interval reported in \cite{FNWF_Ales} under comparable measurement conditions, falls within the range reported for \ac{MMW} vehicular channels in \cite{VTS}, and still provides a sufficient number of channel snapshots for reliable estimation. This corresponds to $N_{\mathrm{stat}} = 781$ time samples and $L_{\mathrm{stat}} = 40$ stationarity regions. The CTF is denoted by $H^{(i)}[j,n]$, where $j \in \{0,\dots,J-1\}$ is the subcarrier index, $n \in \{0,\dots,N_{\mathrm{stat}}-1\}$ is the time index within a stationarity region, and $i \in \{0,\dots,L_{\mathrm{stat}}-1\}$ denotes the stationarity region.

The received power at the $j$-th frequency bin and the $n$-th time snapshot is
\vspace{-1mm}
\begin{equation}
P^{(i)}[j,n] = \left|H^{(i)}[j,n]\right|^2 .
\end{equation}

\begin{figure}[h]
    \centering
    \begin{subfigure}[b]{0.49\linewidth}
        \centering
        \includegraphics[width=\linewidth]{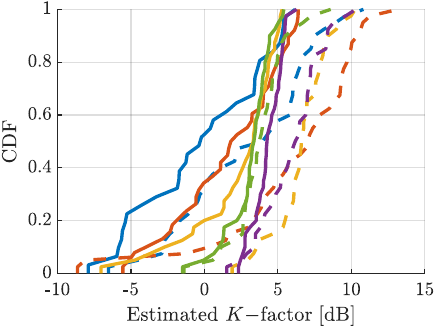}
        \caption{}
        \label{fig:CDF_K}
    \end{subfigure}
    \hfill
    \begin{subfigure}[b]{0.485\linewidth}
        \centering
        \includegraphics[width=\linewidth]{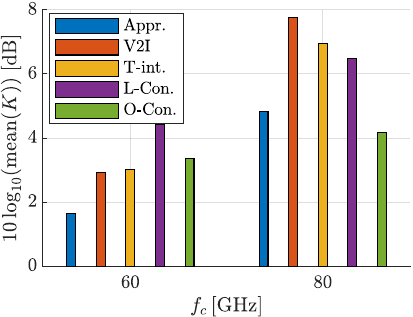}
        \caption{}
        \label{fig:K_comparison}
    \end{subfigure}
    \caption{Empirical \acp{CDF} of the estimated $K$-factor for the considered scenarios~(a), with the same curve labeling as in Fig.~\ref{fig:CDF_RMS_Delay}, and the deterministic two-point characterization (b).}
    \label{fig:K_factor}
    \vspace{-6mm}
\end{figure}

The mean received power and its \ac{RMS} variation within the $i$-th stationarity region are
\vspace{-1mm}
\begin{equation}
\bar{P}^{(i)} =
\frac{1}{J N_{\mathrm{stat}}}
\sum\nolimits_{j=0}^{J-1}
\sum\nolimits_{n=0}^{N_{\mathrm{stat}}-1}
P^{(i)}[j,n],
\end{equation}
\begin{equation}
\nu_P^{(i)} =
\sqrt{
\frac{1}{J N_{\mathrm{stat}}}
\sum\nolimits_{j=0}^{J-1}
\sum\nolimits_{n=0}^{N_{\mathrm{stat}}-1}
\left(P^{(i)}[j,n]-\bar{P}^{(i)}\right)^2
}.
\end{equation}
The $K$-factor is estimated for each stationarity region using the moment-based estimator \cite{greenstein}
\begin{equation}
K^{(i)} =
\sqrt{(\bar{P}^{(i)})^2-(\nu_P^{(i)})^2}
\,/\,
(\bar{P}^{(i)}-\sqrt{(\bar{P}^{(i)})^2-(\nu_P^{(i)})^2}).
\end{equation}
The empirical \acp{CDF} of the estimated $K$-factor for all scenarios and both frequency bands are shown in Fig.~\ref{fig:CDF_K}. The corresponding mean values are listed in Table~\ref{tab:K_mean_values} and compared in Fig.~\ref{fig:K_comparison}. These results provide a deterministic two-point characterization of the measured band-to-band variation for each scenario and should not be used for interpolation or extrapolation to other frequencies.

\begin{table}[h]
\captionsetup{justification=raggedright,singlelinecheck=false}
\caption{Mean estimated $K$-factor values in dB.}
\label{tab:K_mean_values}
\centering
\begin{tabular*}{\columnwidth}{@{\extracolsep{\fill}}lccccc}
\toprule
\textbf{Freq.} & \textbf{Appr.} & \textbf{V2I} & \textbf{T-int.} & \textbf{L-Con.} & \textbf{O-Con.} \\
\midrule
\textbf{$60\,GHz$} & 1.637 & 2.924 & 3.003 & 4.417 & 3.354 \\
\textbf{$80\,GHz$} & 4.831 & 7.751 & 6.953 & 6.470 & 4.178 \\
\bottomrule
\end{tabular*}
\vspace{-7mm}
\end{table}
\subsection{Discussion}

The measured channel parameters vary with both the vehicular scenario and frequency band. The \ac{RMS} delay spread remains below 30\,ns for most scenarios, indicating limited multipath richness in the considered environment. The lowest values are observed for the \ac{V2I} and T-intersection scenarios, whereas the convoy scenarios exhibit values up to approximately twice as large, particularly at 80\,GHz. The shorter wavelength at 80\,GHz increases the electrical roughness of building, road, and vehicle surfaces, potentially increasing diffuse scattering relative to specular reflection and affecting the number and relative power of detectable \acp{MPC}.

The \ac{RMS} Doppler spread is more strongly affected by the relative vehicle motion. The highest values occur in the approaching scenario, reaching approximately 2.5\,kHz at 80\,GHz, while substantially lower values are observed in the convoy scenarios due to the similar vehicle velocities. The estimated $K$-factor indicates a stronger deterministic component in the \ac{V2I} and T-intersection scenarios and a larger contribution of scattered \acp{MPC} in the approaching scenario. Atmospheric absorption is negligible over the considered distances. However, the observed band-to-band differences cannot be attributed solely to propagation frequency, as the antenna patterns, link budgets, and effective dynamic ranges of the two measurement chains also affect the visibility of weaker \acp{MPC}.

% === XI. Conclusions =============
\vspace{-2mm}
\section{Conclusions}
\label{sec_conclusion}

This paper presented a measurement-based characterization of
dual-band \ac{MMW} vehicular channels at 60 and 80\,GHz in urban campus environment. The results show that the channel behavior is strongly scenario-dependent, with relatively low delay dispersion but more pronounced differences in Doppler characteristics and the relative contribution of deterministic and scattered propagation components.

% or


% ============================================
%\appendices
%Appendix one text goes here %\cite{Roberg2010}.

%\section{}

%\section*{Acknowledgment}

%The authors would like to thank D. Root for the loan of the SWAP. The SWAP that can ONLY be usefull in Boulder...

\ifCLASSOPTIONcaptionsoff
  \newpage
\fi



%\begin{thebibliography}{1}


\IEEEtriggeratref{19}  % number of reference
\bibliographystyle{IEEEtran}
\bibliography{IEEEabrv,Bibliography}

\vfill


\end{document}